\documentclass[final,5p,longtitle]{elsarticle}
\usepackage{etoolbox}

\makeatletter
\patchcmd{\MaketitleBox}
  {\hrule\vskip12pt}
  {\newpage\hrule\vskip12pt}
  {}{}
\makeatother

\pdfoutput=1
\usepackage{hyperref,amsmath,amssymb,amsfonts,gensymb,comment,stackengine,graphicx,xcolor,lmodern,mathtools,siunitx,subcaption,textcomp,overpic}
\usepackage[T1]{fontenc}
\usepackage{tabularray,multirow,lineno}
\usepackage{tikz}
\usepackage{changepage}
 
\hypersetup{
    colorlinks=true,
    linkcolor=blue,
    urlcolor=cyan,
    citecolor=green,
    filecolor=magenta
}
\journal{Advances in Space Research}
\newcommand{\til}{{\raise.17ex\hbox{$\scriptstyle\sim$}}}
\usepackage{marginnote}

\newcommand{\quant}[2]{\ensuremath{{#1}\,\mathrm{#2}}}
\newcommand{\squant}[2]{\ensuremath{\til{#1}\,\mathrm{#2}}}

\hypersetup{
  pdftitle  = {The First Science Flight of the GAPS Antarctic Balloon Experiment},
  pdfauthor = {Field Rogers},
  pdfkeywords = {Balloon instrumentation; Scintillation detectors; Silicon detectors; Passive temperature control; Cosmic ray; Dark matter detector}
}

\begin{document}
\newpageafter{title}
\newpageafter{author}
\newpageafter{abstract}

\begin{frontmatter}
    \title{The First Science Flight of the GAPS Antarctic Balloon Experiment}
    
    \author{The GAPS Collaboration}
    \author[JAXA]{Kazutaka Aoyama}
    \author[NEU]{Tsuguo Aramaki}
    \author[UCLA]{Padrick Beggs}
    \author[Trieste,IFPU]{Mirko Boezio}
    \author[UCSD]{Steven E.\ Boggs}
    \author[Trieste]{Valter Bonvicini} 
    \author[UCSD]{Gabriel Bridges}
    \author[Napoli]{Donatella Campana}
    \author[SSL]{Scott Candey}
    \author[SSL]{William W.\ Craig}
    \author[UH]{Philip von Doetinchem}
    \author[NEU]{Conor Earley} 
    \author[UCLA]{Erik Everson}
    \author[ORNL]{Lorenzo Fabris}
    \author[UCLA]{Sydney Feldman}
    \author[JAXA]{Hideyuki Fuke}
    \author[CU]{Florian Gahbauer}
    \author[UH]{Cory Gerrity}
    \author[Pavia,Bergamo]{Luca Ghislotti}
    \author[CU]{Charles J.\ Hailey}
    \author[UCLA]{Takeru Hayashi}
    \author[Tokai]{Akiko Kawachi}
    \author[Tokai]{Kai Konoma}
    \author[ROIS]{Masayoshi Kozai} 
    \author[Pavia,Bergamo]{Paolo Lazzaroni}
    \author[SSL]{Alexander Lowell}
    \author[Pavia,Bergamo]{Massimo Manghisoni} 
    \author[Rome]{Matteo Martucci}
    \author[Tohoku]{Keita Mizukoshi}
    \author[Trieste]{Emiliano Mocchiutti} 
    \author[SSL]{Brent Mochizuki}
    \author[Shinshu]{Kazuoki Munakata}
    \author[Trieste,IFPU]{Riccardo Munini}
    \author[JAXA]{Shun Okazaki}
    \author[Heliospace]{Jerome Olson}
    \author[UCLA]{Rene A.\ Ong}
    \author[Napoli]{Giuseppe Osteria}
    \author[Rome]{Francesco Palma} 
    \author[CU]{Kaliro\"e Pappas}
    \author[CU]{Kerstin Perez}
    \author[Napoli,UNapoli]{Francesco Perfetto}
    \author[Pavia,UPavia]{Lodovico Ratti}
    \author[Pavia,Bergamo]{Valerio Re}
    \author[Pavia,Bergamo]{Elisa Riceputi}
    \author[Creighton]{Brandon Roach}
    \author[SSL,DADDAA,Dunlap]{Field R.\ Rogers\corref{cor1}}
    \ead{field.rogers@utoronto.ca}
    \author[UChicago]{Nathan Saffold}
    \author[Kanagawa]{Suzuto Sakamoto} 
    \author[Rome,UTrento]{Pratiksha Sawant}
    \author[Napoli,UNapoli]{Valentina Scotti}
    \author[Kanagawa]{Yuki Shimizu}
    \author[Rome,URome]{Roberta Sparvoli}
    \author[UH]{Achim Stoessl} 
    \author[NEU]{Arathi Suraj}
    \author[Firenze,UFirenze]{Alessio Tiberio}
    \author[UH]{Grace Tytus}
    \author[Firenze]{Elena Vannuccini}
    \author[CU]{Sarah Vickers}
    \author[Rome,URome2]{Luigi Volpicelli}
    \author[SJTU]{Zhen Wu}
    \author[SJTU]{Mengjiao Xiao}
    \author[SJTU]{Jinghe Yang}
    \author[CU,MIT]{Kelsey Yee}
    \author[JAXA]{Tetsuya Yoshida}
    \author[Trieste]{Gianluigi Zampa}
    \author[SJTU2]{Jiancheng Zeng}
    \author[UCLA]{Jeffrey Zweerink}
    \cortext[cor1]{Corresponding author}
    
    \address[JAXA]{Institute of Space and Astronautical Science, Japan Aerospace Exploration Agency (ISAS/JAXA), Sagamihara, Kanagawa 252-5210, Japan.}
    \address[NEU]{Northeastern University, 360 Huntington Avenue, Boston, MA 02115, USA.}
    \address[UCLA]{University of California, Los Angeles, Los
    Angeles, CA 90095, USA.}
    \address[Trieste]{INFN, Sezione di Trieste, I-34149 Trieste, Italy.}
    \address[IFPU]{IFPU, I-34014 Trieste, Italy.}
    \address[UCSD]{Department of Astronomy \& Astrophysics, University of California, San Diego, La Jolla, CA 90037, USA.}
    \address[Napoli]{INFN, Sezione di Napoli, I-80126 Naples, Italy.}
    \address[SSL]{Space Sciences Laboratory, University of California, Berkeley, 7 Gauss Way, Berkeley, CA 94720, USA.}
    \address[UH]{University of Hawaii at Manoa, Honolulu, HI 96822 USA.}
    \address[ORNL]{Oak Ridge National Laboratory, Oak Ridge, TN 37831, USA.}
    \address[CU]{Columbia Astrophysics Laboratory, Columbia University, New York, NY 10027, USA.}
    \address[Pavia]{INFN, Sezione di Pavia, I-27100 Pavia, Italy.}
    \address[Bergamo]{Università di Bergamo, I-24044 Dalmine (BG), Italy.}
    \address[Tokai]{Tokai University, Hiratsuka, Kanagawa 259-1292, Japan. }
    \address[ROIS]{Polar Environment Data Science Center, Co-creation Center for Future Science Systems Research Organization of Information and Systems, Tachikawa, Tokyo 190-0014, Japan.}
    \address[Rome]{INFN, Sezione di Rome "Tor Vergata", I-00133 Rome, Italy.}
    \address[Tohoku]{Tohoku University, Aoba-6-3 Aramaki, Aoba Ward, Sendai, Miyagi 980-8578, Japan.}
    \address[Shinshu]{Shinshu University, Matsumoto, Nagano 390-8621, Japan.}
    \address[Heliospace]{Heliospace Corporation, 2448 6th St., Berkeley, CA 94710, USA.}
    \address[UNapoli]{Università di Napoli "Federico II", I-80138 Naples, Italy. }
    \address[UPavia]{Università di Pavia, I-27100 Pavia, Italy.}
    \address[Creighton]{Department of Physics, Creighton University, 2500 California Plaza, Omaha, NE 68178, USA.}
    \address[DADDAA]{David A. Dunlap Department of Astronomy \& Astrophysics, University of Toronto, 50 Saint George St., Toronto, ON M5S 3H4, Canada.}
    \address[Dunlap]{Dunlap Institute for Astronomy \& Astrophysics, University of Toronto, 50 Saint George St., Toronto, ON M5S 3H4, Canada.}
    \address[UChicago]{Department of Physics, University of Chicago, Chicago, IL 60637, USA.}
    \address[Kanagawa]{Kanagawa University, Yokohama, Kanagawa 221-8686, Japan. }
    \address[UTrento]{Università di Trento, Dipartimento di Fisica, V. Sommarive 14, Trento, Italy.}
    \address[URome]{Università di Roma "Tor Vergata", I-00133 Rome, Italy. }
    \address[Firenze]{INFN, Sezione di Firenze, I-50019 Sesto Fiorentino, Florence, Italy.}
    \address[UFirenze]{Università degli Studi Firenze, 50121 Firenze FI, Italy.}
    \address[URome2]{Università di Roma "La Sapienza", Dipartimento di Fisica, P. le A. Moro 2, Rome, Italy.}
    \address[SJTU]{State Key Laboratory of Dark Matter Physics, Key Laboratory for Particle Astrophysics and Cosmology (MoE), Shanghai Key Laboratory for Particle Physics and Cosmology, School of Physics and Astronomy, Shanghai Jiao Tong University, 800 Dongchuan Rd. Minhang District, Shanghai 200240, China.}
    \address[MIT]{Massachusetts Institute of Technology, Cambridge, MA 02139, USA.}
    \address[SJTU2]{State Key Laboratory of Dark Matter Physics, Key Laboratory for Particle Astrophysics and Cosmology (MoE), Shanghai Key Laboratory for Particle Physics and Cosmology, Tsung-Dao Lee Institute, Shanghai Jiao Tong University, 1 Lisuo Road, Pudong District, Shanghai 201210, China.}
    
    \begin{abstract}
    Low-energy (kinetic energy $<$\quant{0.3}{GeV/{\it n}} at top-of-atmosphere) 
    cosmic-ray antideuterons have been discussed for over a quarter century as a dark matter signal that is uniquely free of background from known astrophysics.
    Sensitivity to the antideuteron fluxes predicted from dark matter has been impeded by experimental challenges associated with a low-energy signal that is suppressed by \textasciitilde9 orders of magnitude compared to the total cosmic-ray flux in this energy range. 
    The General Antiparticle Spectrometer (GAPS) is the first experiment optimized for low-energy cosmic-ray antideuterons from dark matter.
    The instrument also enables a precision antiproton spectral measurement extending into an unexplored low-energy range, world-leading sensitivity to low-energy antihelium nuclei, and high-statistics light-nucleus spectra. 
    A novel exotic-atom-based particle identification technique facilitates the large instrument acceptance and robust background rejection required for the rare signal, and a polar stratospheric platform minimizes geomagnetic attenuation of low-energy charged particles. 
    In the first of several planned science flights, GAPS launched into the stratosphere on 15 December, 2025 and flew for 25 days above the continent of Antarctica. 
    This contribution presents the trajectory, operational stability, and data overview for this successful first flight.
    \end{abstract}


\end{frontmatter}


\section{Introduction}\label{sec:intro}

The fundamental nature of the dark matter is a central question of physics in the 21\textsuperscript{st} century. 
Astrophysical searches scour the sky for the final-state products of Galactic dark matter interactions, in the form of charged cosmic-ray, neutrino, or photon signals \cite{indirectReview2020}. 
These channels offer complementary probes of dark matter, with astrophysical antiprotons providing leading limits on generic weakly interacting massive particle models over a wide mass range \cite{Calore22,DbarReview}.

A central challenge for astrophysical dark matter detection lies in the large and often poorly constrained backgrounds arising from standard astrophysical processes, including the lifecycles of stars and the collision of resulting cosmic-rays with the interstellar material. 
In recent decades, anomalies have been associated with possible dark matter explanations in diverse channels including local \squant{10}{GeV} antiprotons \cite{AMSPbar,Aguilar21}, GeV-scale gamma-rays from the Galactic Center \cite{Goodenough09}, and local TeV-scale positrons \cite{PamelaPositrons,LATpositrons,CaletPositrons,DampePositrons,Aguilar19}. 
All have led to years of debate about either the significance of the reported excess relative to the background or the possibility of new astrophysical sources. 
No signal has been unambiguously attributed to the particle interactions of dark matter \cite{indirectReview2020}.

In contrast, low-energy (kinetic energy $<$0.3\,GeV/$n$ at top-of-atmosphere) antideuterons are a unique low-background probe for discovery. 
Diverse dark matter models predict a small flux of low-energy antideuterons, typically a few $10^{-6}$\,[(GeV/$n$)$\cdot$m$^{2}\cdot$sr$\cdot$s]$^{-1}$. 
Astrophysical production is kinematically suppressed at these energies, resulting in an antideuteron signal that exceeds the predicted background antideuteron flux by two to four orders of magnitude \cite{DbarReview}. 
Antideuterons have remained relevant throughout the transformation of the dark matter landscape in recent decades, with sensitivity to models that evade direct and collider searches, including many that are compatible with anomalies observed in other astrophysical channels ({\it e.g.}, \cite{DbarReview,Brauninger09,Berlin14, Serksnyte22, Korwar25, Randall20,DiMauro26}). 
Low-energy cosmic-ray antideuterons therefore constitute a timely low-background signal, where any detection would indicate new physics. 

Low-energy cosmic-ray antinucleus science has been limited by experimental capability. 
No experiment has been sensitive to the typical antideuteron fluxes predicted from dark matter. 
The current best limits on heavy antinuclei, from BESS-Polar II, exclude antideuteron fluxes larger than $6.7\times 10^{-5}$\,[(GeV/$n$)$\cdot$m$^{2}\cdot$sr$\cdot$s]$^{-1}$
for kinetic energies \quant{0.163 - 1.100}{GeV/}$n$ \cite{BessDbar24,BessHebar12}. 
Meanwhile, at conferences including past COSPAR assemblies, the AMS-02 collaboration has presented antihelium candidate events in the energy range of a few GeV/$n$, and similar numbers of antideuteron candidates ({\it e.g.}, \cite{2022cosp...44.2082c,2022cosp...44.2083c}). Detection of similar numbers of antideuterons and antihelium nuclei is inconsistent with theoretical predictions for both dark matter and background processes  \cite{Acharya18,Shukla_2020}, and would imply even more extraordinary origins ({\it e.g.},   \cite{bykov2023antistarspossiblesourcesantihelium,Fedderke2024Fireball,Winkler2023StronglyCoupledAntihelium,dimauro2026enhancedcosmicrayantinucleifluxes}). 
Both the need for improved antideuteron sensitivity and the current ambiguity with respect to antihelium motivate an experimental program designed for sensitivity to low-energy cosmic-ray antinuclei.


\section{The GAPS Program}\label{sec:gaps}

The General Antiparticle Spectrometer (GAPS) is the first experiment optimized for sensitivity to the low-energy cosmic-ray antideuteron fluxes predicted from dark matter \cite{Mori,HaileyGAPS1,HaileyGAPS2,AntideuteronAramakiSensitivity}. 
The same instrument delivers a high-statistics antiproton spectrum extending to an energy range below that of any previous instrument \cite{AntiprotonAramakiSensitivity,GapsAntiprotonSensitivity}, sensitivity to antihelium-3 nuclei at lower energies and with different sources of systematic uncertainty than AMS-02 \cite{GapsHeBarSensitivity,StoesslICRC21}, and light positive nucleus fluxes in an energy range overlapping with Voyager \cite{MuniniDeuteron}. 
The target GAPS sensitivity assumes several flights utilizing NASA's Antarctic long-duration balloon (LDB) platform, 
which provides capability for multi-week flights over land with the possibility to recover and re-fly a payload \cite{Miles25}.

The GAPS sensitivity is enabled by a novel exotic-atom-based particle identification method \cite{KEK06,KEK13},  relevant for negatively-charged low-energy cosmic-rays. 
The exotic atom strategy offers two distinct advantages relative to conventional magnetic spectrometer approaches. 
First, the exotic atom signature enables high-confidence rejection of the abundant positive nucleus background and discrimination between antinucleus species (\autoref{sec:pid}).
Second, the absence of a magnet facilitates a large geometric acceptance 
for low-energy cosmic rays within the weight and size constraints of the LDB platform while allowing low-energy particles to reach the sensors instead of being absorbed in magnet material (\autoref{sec:inst}).

\subsection{Particle Identification with Exotic Atoms}\label{sec:pid}

\begin{figure*}
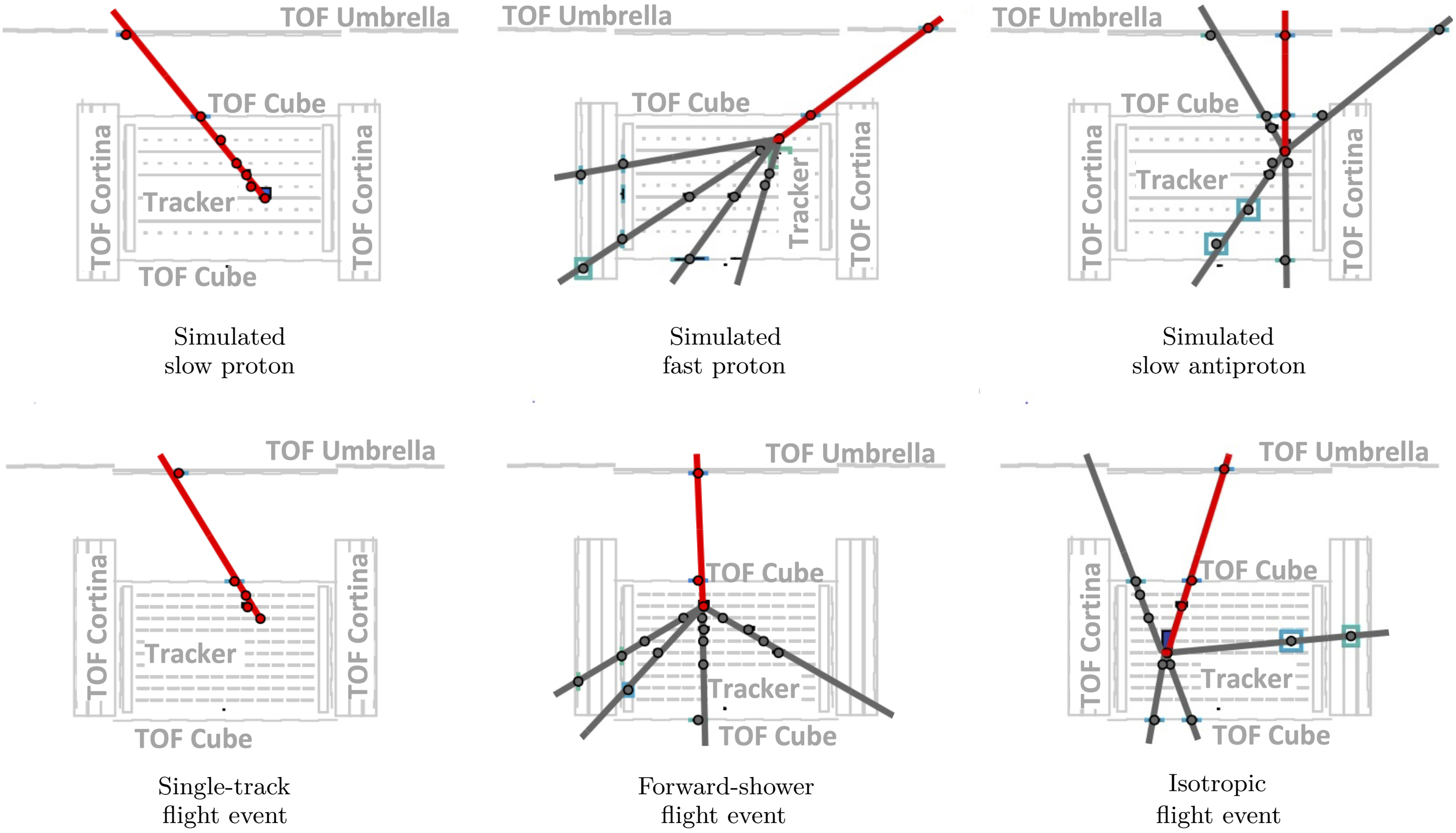

\centering
\begin{overpic}[width=\textwidth, trim=840 3200 4770 2200,clip]
{event_displays_MC_data.png}
\put(11.8,33){\small Simulated}
\put(11.15,31){\small slow proton}
\put(10.7,2){\small Single-track}
\put(11.0,0){\small flight event}
\put(46.0,33){\small Simulated}
\put(45.5,31){\small fast proton}
\put(43.8,2){\small Forward-shower}
\put(45.4,0){\small flight event}
\put(80.0,33){\small Simulated}
\put(77.9,31){\small slow antiproton}
\put(80.4,2,2){\small Isotropic}
\put(79.55,0){\small flight event}
\end{overpic}
\caption{\label{fig:dataMC}Event displays for sample reconstructed simulated events (upper) and events from flight data (lower). 
The simulated events include a slow proton (generated with $\beta = 0.44$), a fast proton (generated with $\beta = 0.98$), and a slow antiproton (generated with $\beta = 0.49$). 
The events from flight data include examples of stopping single track, forward shower, and isotropic event morphologies. 
The simulated events were generated using \texttt{geant4} \cite{geant4} with a realistic mass model including passive and active elements.
These two-dimensional projections illustrate only a portion of the active sensors in the mass model (light gray). 
Circles indicate energy depositions in sensitive detector volumes. Lines indicate the reconstructed primary (red) and secondary (gray) tracks \cite{Reconstruction}. }
\end{figure*}

\begin{figure*}
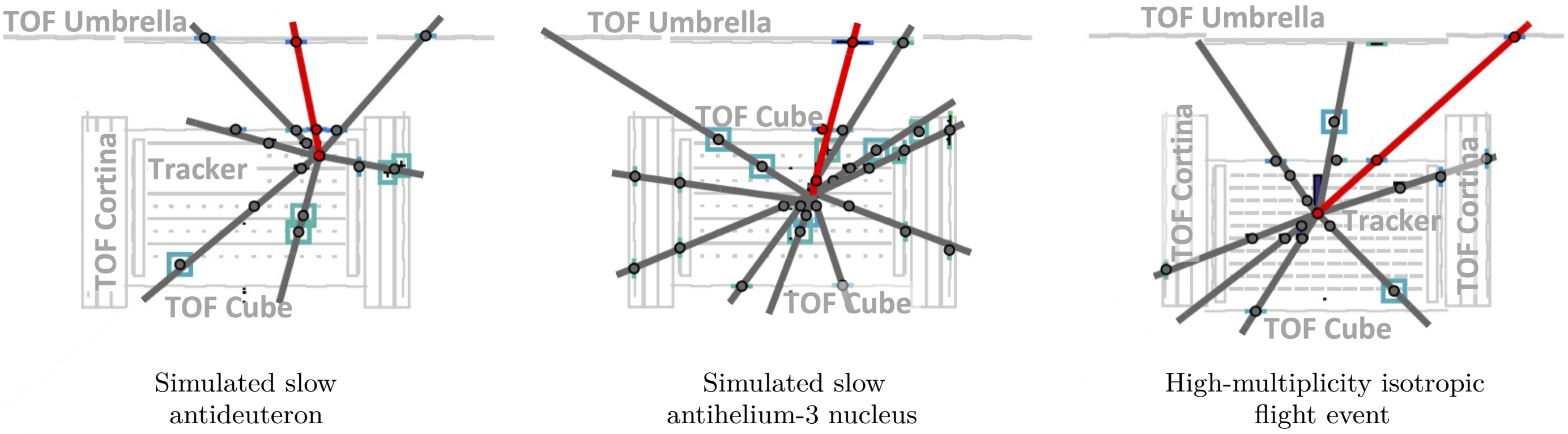

\centering
\begin{overpic}[width=\textwidth, trim=840 3150 4770 3860,clip]
{event_displays_high_multiplicity.png}
\put(9.6,3){\small Simulated slow}
\put(10.55,1){\small antideuteron}
\put(44.5,3){\small Simulated slow}
\put(42.2,1){\small antihelium-3 nucleus}
\put(73.9,3){\small High-multiplicity isotropic}
\put(79.6,1){\small flight event}
\end{overpic}
\caption{\label{fig:heavy}Reconstructed high-multiplicity isotropic events, including a simulated antideuteron (generated with $\beta = 0.29$), a slow antihelium-3 nucleus (generated with $\beta = 0.39$), and a high-multiplicity isotropic event from the flight data. The display of mass model, energy depositions, and reconstructed tracks are as in \autoref{fig:dataMC}. 
}
\end{figure*}

The GAPS detector consists of a multi-layer silicon Tracker surrounded by a plastic scintillator time-of-flight (TOF) system \cite{GapsInst}. 
As depicted in \autoref{fig:dataMC} (simulated slow antiproton) and \autoref{fig:heavy} (simulated slow antideuteron and antihelium-3 nucleus), an incident low-energy antinucleus first traverses two layers of the TOF, providing a velocity measurement. It then slows to a stop via ionization and excitation (d$E$/d$x$) losses in the active and passive materials of the Tracker. In the GAPS energy range, the combination of velocity and stopping depth serves as a mass spectrometer. 
The negatively-charged antinucleus is then captured into an atomic orbital of one of the target atoms, forming an exotic atom in an excited state. The exotic atom de-excites, producing X-rays at energies characteristic of the exotic atom system, some of which are detected in the surrounding Tracker sensors. Finally, the nucleus-antinucleus system annihilates, producing an isotropic shower of secondary particles, including charged hadrons that leave tracks in the Tracker and TOF. For a given incident velocity, the combination of energy loss patterns, stopping depth, X-ray energies, and secondary tracks uniquely identify different antinucelus species \cite{Mori,HaileyGAPS1,HaileyGAPS2,AntideuteronAramakiSensitivity,GapsHeBarSensitivity}.

Positive nucleus backgrounds are identified based on track morphology and kinematics. \autoref{fig:dataMC} shows the simulated and reconstructed event topology for a slow antiproton interacting in GAPS, alongside two simulated protons illustrating the various morphologies of the positive nucleus background. 
The slow antiproton (upper right) 
features 
the distinct isotropic topology associated with annihilation at rest. 
At velocities comparable to the target antinucleus signal region ($\beta\lesssim0.6$, for relativistic velocity $\beta = v/c$, $v$ the velocity and $c$ the speed of light), positive nuclei typically slow to stop in the detector, leaving a single track. As illustrated by the simulated slow proton (upper left), these events are easily distinguished based on the absence of secondary tracks. 
Highly-relativistic positive nuclei can pass through the entire detector leaving a single track (not pictured) 
or interact in the instrument to form a forward shower of secondary particles (upper center). These events are distinguished from the slow antinuclei based on both the velocity measurement and energy deposition patterns, as well as the kinematics and boosted topology of the secondary tracks \cite{GapsAntiprotonSensitivity}.

\subsection{The GAPS Antarctic Balloon Payload}\label{sec:inst}

\begin{figure*}
\centering
\begin{overpic}[width=0.6972\textwidth, trim=0 0 10 0]{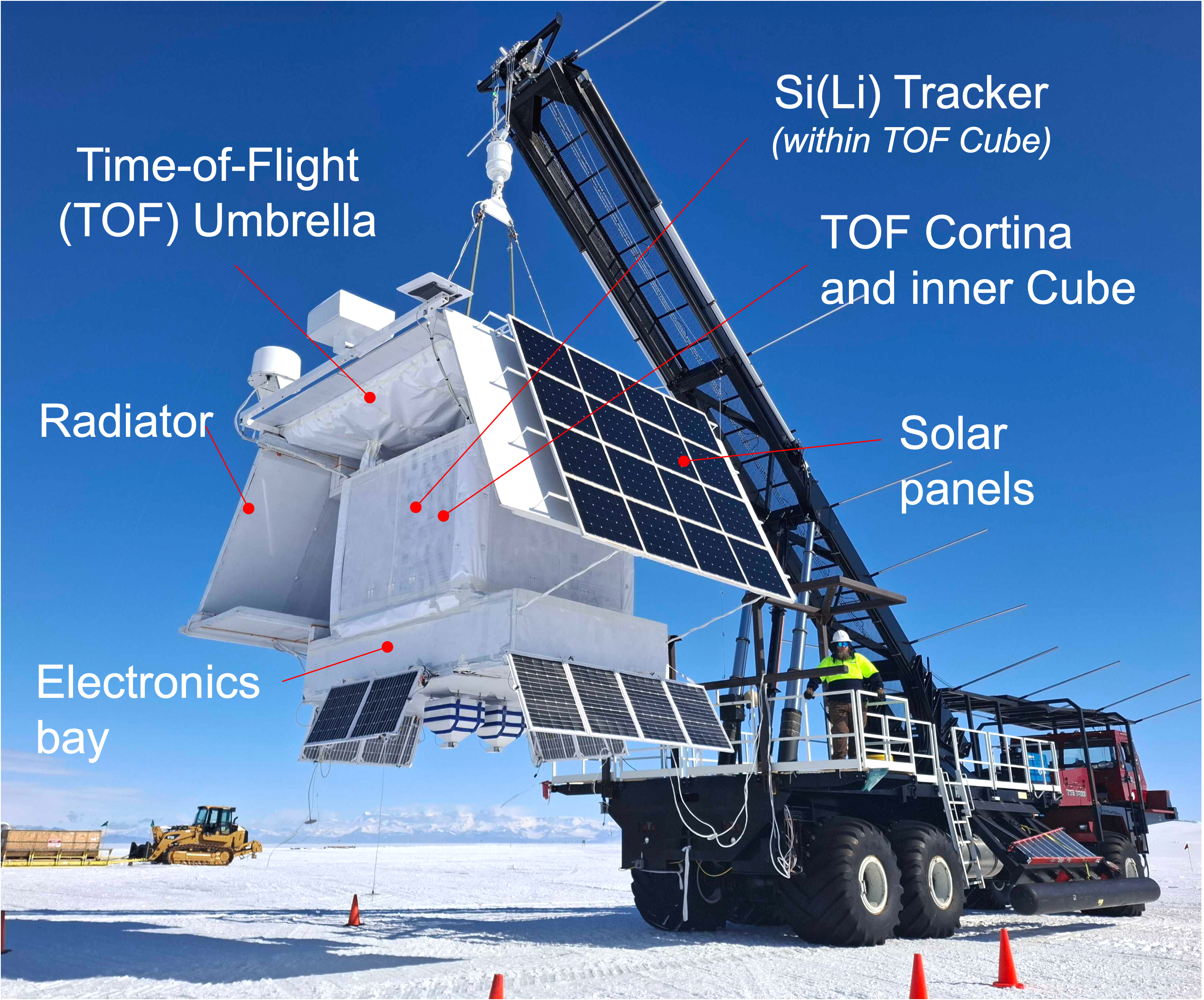}
\put(3,78){\textcolor{white}{(a)}} 
\end{overpic}
\begin{overpic}[width=0.2728\textwidth, trim=320 0 7 0, clip]{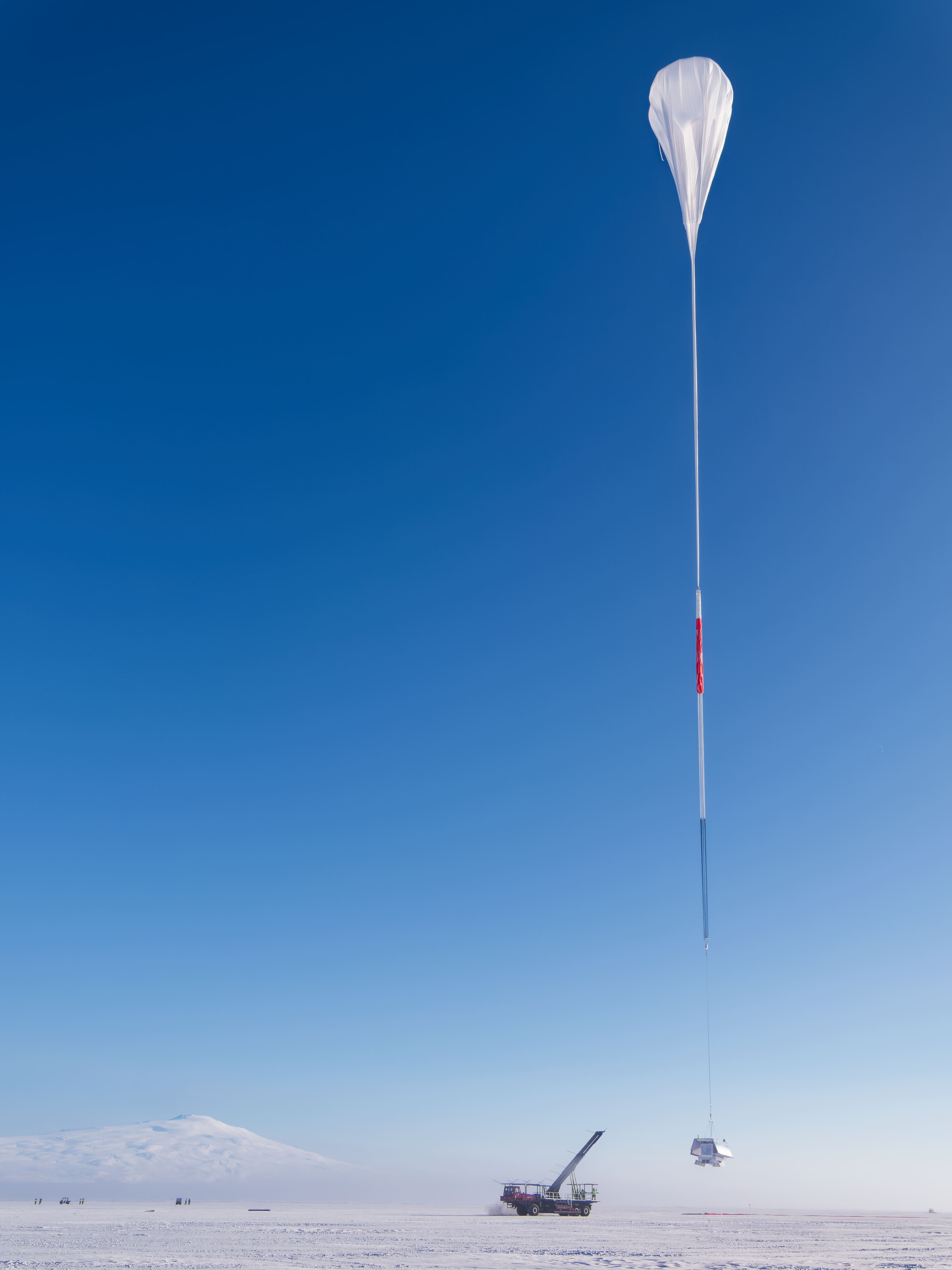}
\put(2,92.7){\textcolor{white}{(b)}}
\end{overpic}\\
\begin{overpic}[width=0.98\textwidth, trim=0 40 0 45, clip]{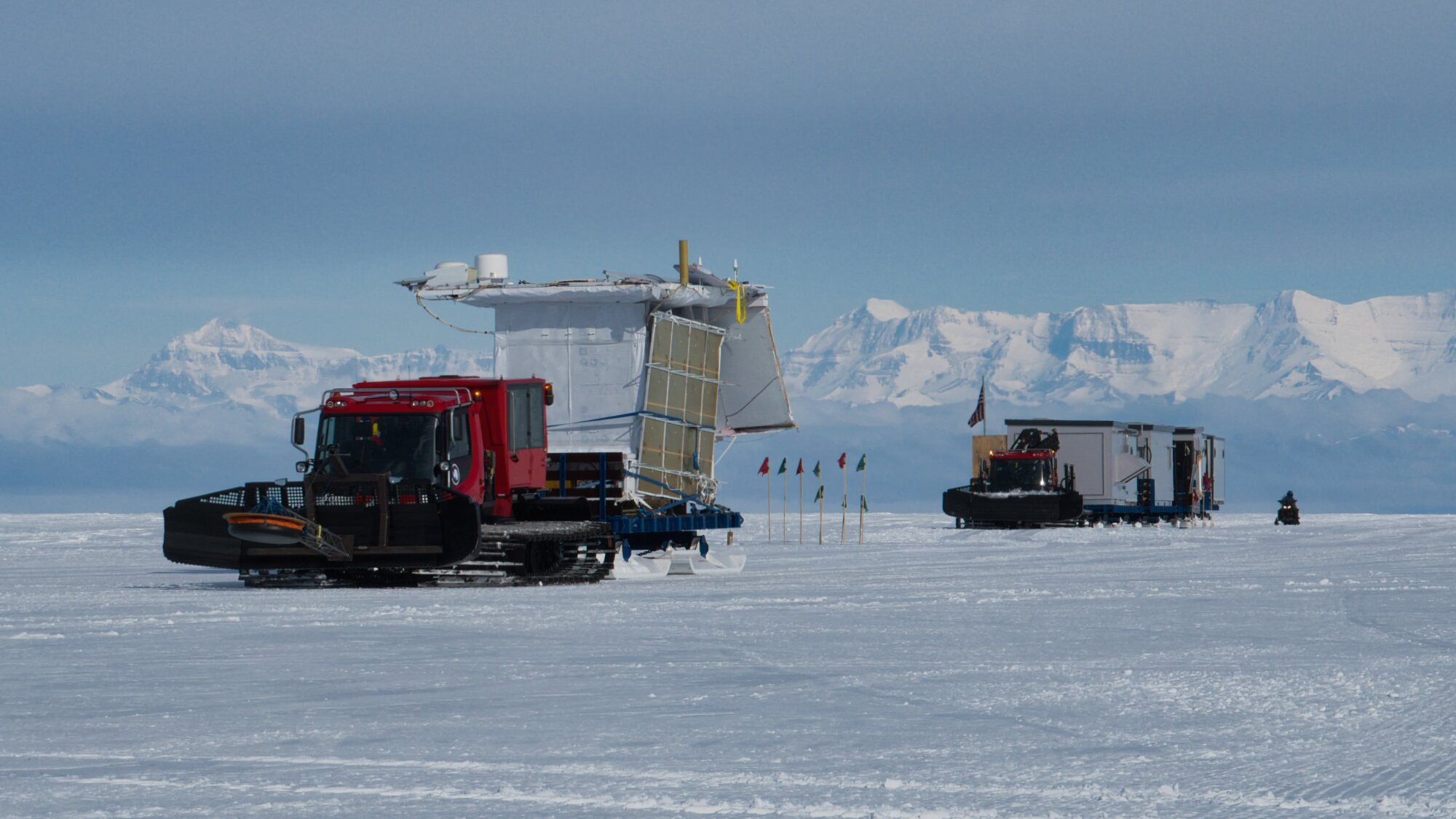}
\put(2,34.3){\textcolor{white}{(c)}}
\end{overpic}
\caption{\label{fig:launch} The GAPS payload (a) on the launch vehicle, with major components illustrated, (b) suspended from the balloon, and (c) after termination of the flight, on a sled during recovery via the Intermediate Science Traverse. Photos (b) and (c) courtesy of NASA/Scott Battaion (used with permission).}
\end{figure*}

The GAPS payload (\autoref{fig:launch}a; detailed in Ref.\ \cite{GapsInst}) is designed for detection of exotic atom signatures within the mass, volume, power, data bandwidth, thermal, and robustness constraints of a LDB mission. 

The \quant{1.5}{m}$\times$\quant{1.5}{m}$\times$\quant{1.0}{m} Tracker is instrumented with $>1000$ custom lithium-drifted silicon (Si(Li)) detectors \cite{Semikon,PerezSiLi,KozaiSiLi,KozaiIEEE,RogersSiLi,RogersIEEE,Kozai21,Xiao23} read out by a novel application-specific integrated circuit (ASIC) \cite{Manghisoni15,Manghisoni18,Manghisoni21,Manghisoni23}. 
This system is designed for i) \squant{15}{m^2sr} acceptance for stopping cosmic-rays in the GAPS energy range (necessary for sensitivity to the target flux levels within several LDB flights), ii) resolution $<$\quant{5}{keV} (FWHM) for energy depositions up to \squant{100}{keV} (sufficient for discriminating between antiprotonic and antideuteronic X-rays), iii) $<$$10\%$ resolution for energy depositions up to \quant{100}{MeV} (for detection of ionization and excitation losses from slowing  particles with charge $|Z|$ = 1 or 2), and iv) cm-scale tracking capability (allowing identification of the annihilation vertex and reconstruction of multiple charged-particle tracks). 

The Si(Li) detectors are operated at temperatures approximately $-35\degree$C, achieved using a multi-loop capillary heat-pipe (MCHP) thermal system. The MCHP system moves heat from the Tracker to the \squant{9}{m^2} radiator and is primarily activated by the heat dissipated by the Tracker electronics themselves \cite{OHP,CapillaryHeatPipe,FukeOHPIEEE,Fuke24}. 
Together, Si(Li) technology with relatively high operating temperature and large-scale MCHP technology enable the large GAPS acceptance by eliminating the mass and power necessary for a cryostat. 

The time-of-flight (TOF) system consists of 160 plastic scintillator paddles instrumenting $>$\quant{40}{m^2}. The paddles are read out by six silicon photomultipliers (SiPMs) on each end, with signal processing via custom electronics that facilitate \quant{<400}{ps} (1$\sigma$) time-of-flight resolution as well as timing, energy, and position information for charged particle tracking. 
The TOF paddles enclose the Tracker in two layers. The inner Cube completely surrounds the Tracker, while the outer Umbrella and Cortina surround the top and sides of the Cube, respectively, enabling time-of-flight measurement over a wide zenith angle range \cite{GapsInst,QuinnICRC19,QuinnICRC21,Feldman23}. 

The custom TOF electronics also deliver a high-speed trigger for the entire instrument. The trigger logic combines multiplicity, isotropy, and energy information for energy depositions in the TOF paddles. 
Several trigger modes are implemented, with the capability to scale the fraction of triggers accepted in each mode and operate with multiple modes enabled simultaneously \cite{GapsInst}. 

Prior to the first Antarctic flight, hardware components were demonstrated in a prototype GAPS flight \cite{FukePGAPS,MognetPGAPS,DoetinchemPGAPS} as well as additional test flights with elements of the thermal system \cite{Okazaki24}. Payload integration and performance during ground commissioning are detailed in Ref.~\cite{GapsInst}. The in-flight calibration and performance of the detector subsystems as well as the flight performance of the thermal system are deferred to dedicated future publications.


\section{Commissioning and First Antarctic Flight}\label{sec:flight}

\subsection{Integration and Testing}
Integration, space qualification, and ground calibration of the GAPS payload were carried out during several campaigns leading up to the Antarctic launch. 
A functional prototype was assembled starting in late 2020 at MIT's Bates Research and Engineering Center. This prototype consisted of 10\% of the entire Tracker and TOF, along with supporting electronics and thermal system, and validated integration procedures and key performance requirements. The gondola structure, flight thermal system, ground cooling system, and initial Tracker integration were then completed at MIT in 2021-22, followed by full Tracker, TOF, and flight electronics integration at  UC Berkeley's Space Sciences Laboratory 
from September 2022 to May 2023. A payload-level thermal-vacuum test was carried out in June 2023 at the National Testing Systems commercial facility in El Segundo, CA. This was followed by re-integration and ground calibration at Columbia University's Nevis Laboratories 
from July 2023 to May 2024. Compatibility with the ballooncraft was established and further ground calibration data collected during a campaign at the Columbia Scientific Balloon Facility (CSBF) in Palestine, TX in summer 2024. 

During the 2024/25 Antarctic summer season, GAPS was integrated and calibrated at the LDB facility at McMurdo Station. However, weather conditions precluded launch on all seven attempts. The payload remained on the ice during the 2025 Antarctic winter, with cold-sensitive electronics units removed to warm storage. In a second Antarctic campaign during the 2025/26 season, functionality was verified, final ground calibration data collected, and compatibility re-established prior to the launch window. 

\subsection{Flight Trajectory and Recovery}\label{sec:traj}

\begin{figure}
\centering
\includegraphics[width=\columnwidth,trim= 0 27 30 0, clip]{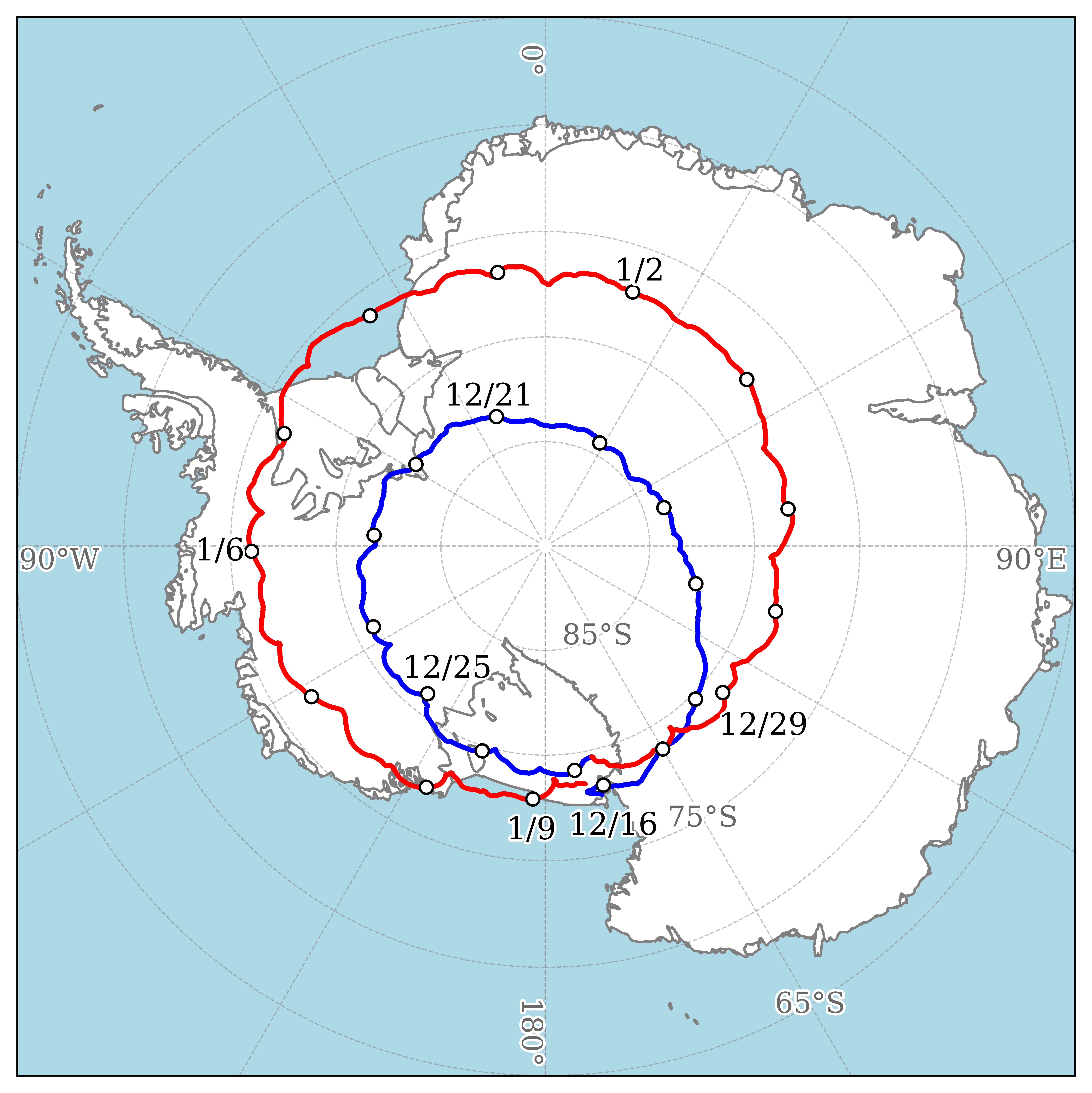}
\caption{\label{fig:trajectory}The GAPS payload circled the continent of Antarctica twice prior to termination 50 nautical miles from the launch site. Map made with Natural Earth.}
\end{figure}

GAPS launched from the LDB site at approximately 5:37 local time on December 16, 2025 (16:37 on December 15 UTC). 
\autoref{fig:launch}b depicts the balloon and payload following release from the launch vehicle. 
As illustrated in \autoref{fig:trajectory}, GAPS made two full circulations around the continent of Antarctica, with a maximum altitude of \quant{36.9}{km} above sea level. In total, GAPS was aloft for 25 days, 2 hours, and 53 minutes.

The flight was terminated 50 miles from the launch site. 
Recovery of the payload was completed in-season. 
The payload was returned via sled (\autoref{fig:launch}c) to the LDB facility by the Intermediate Science Traverse on its return from the South Pole Station. Upon visual inspection, no mechanical damage to the sensitive detector elements or the electronics units was immediately apparent. The payload was disassembled and the re-usable components shipped off-continent within the 2025/26 Antarctic summer season, in preparation for future flights.

\subsection{Flight Commissioning}
The payload rotated freely during the initial ascent. Accordingly, GAPS launched with the Tracker warm and with some electronics units powered off to conserve battery power until the nominal orientation of solar panels and radiator could be established.

Pointing was established approximately 4 hours after launch via the CSBF-provided rotator. 
The balloon reached its initial float altitude approximately 5 hours after launch. 
After pointing was established, the remaining electronics units were powered on, Tracker cooling began via the MCHP thermal system, the initial TOF calibrations were completed, and the TOF flight operating mode was established. Bias was applied to each row of Si(Li) detectors as they reached their safe operating temperature during cooling. After all detectors were biased and initial calibration data were collected, the Tracker was configured in its flight operating mode with TOF trigger. A second set of Tracker calibrations were recorded about a day later, after temperatures had stabilized. Finally, TOF trigger thresholds were adjusted a few days into the flight, following a gain calibration using the in-flight data.

\subsection{Thermal Stability}\label{sec:thermal}
Following initial cooling, the Tracker thermal performance exceeded requirements. All Si(Li) detectors reached the required operating temperature range. 
Daily temperature variations of nearly $\pm15\degree$C were recorded on the exterior Tracker wall. However, within the Tracker volume, all of the Si(Li) detectors exceeded the required thermal stability of $\pm5\degree$C, with maximum daily fluctuations ranging from $\pm0.4\degree$C for the most stable detectors to $\pm3\degree$C for the most variable. 
The details of the thermal performance and modeling are deferred to a dedicated paper \cite{Aoyama27}.

With the exception of the battery box, all of the electronics units also reached stable thermal states within their safe operating temperature ranges. 
Daily temperature fluctuations were consistently observed throughout the gondola, but no longterm trends were observed relative to nearby passive gondola elements. 
By contrast, the battery box did not reach thermal equilibrium. An upward drift in daily high temperatures was recorded throughout the flight, with resistive heating on a battery contact identified as a possible cause. 
Actions for mitigation were prepared, but they were never required. 
Ultimately, the temperature of the battery box did not interfere with normal data taking.

\subsection{Electronics and Power}\label{sec:electronics}

With two exceptions, the performance of the gondola electronics, including computers, Ethernet switches, serial communication server, thermal monitoring and control systems, and power distribution units, was consistent after the initial commissioning period until initiation of the termination procedure. 
On 26 December, 2025, functionality was lost in one of the Ethernet switches due to a suspected cosmic ray-induced event. However, full functionality was restored following a power cycle.
Additionally, one of the data drives on the gondola control unit (GCU; the central computer) was lost during flight and could not be recovered. However, considering its redundant drives, the GCU was able to write data to disk over the duration of the flight.  

\begin{table}
\begin{centering}
\caption{\label{tab:power_budget} Power budget and mean actual in-flight consumption by the GAPS Science Payload. }
\begin{tblr}{colspec={|lll|},hlines,width=\textwidth}
\centering
{System}  & {Budget [W]} & {Actual [W]}  \\
\hline
Tracker & 250 & 267 \\
TOF & 500 &  495 \\
Thermal\textsuperscript{*} & 250 & 19 \\
Gondola Control\textsuperscript{$\dagger$} & 100 &  62 \\
Starlink\textsuperscript{$\ddagger$} & 100  & 83 \\ 
\hline
Total Consumption & 1200 &  926  \\
\end{tblr}\newline
\end{centering}
\small
\textit{\raggedright \textsuperscript{*}The Thermal budget includes resistive heaters that would have been used to restore MHCP circulation if the Tracker had become too cold, as well as heaters intended to warm individual electronics units in the payload. The actual consumption reflects that neither mitigation was required in flight, and the Thermal system is otherwise nearly passive.}\\
\textit{\raggedright \textsuperscript{$\dagger$}The central computer, network, serial communications, and monitoring units not included in other systems comprise the Gondola Control system, detailed in \cite{GapsInst}.}\\
\textit{\raggedright \textsuperscript{$\ddagger$} 
The Starlink unit (discussed in \autoref{sec:tmcm}) was powered by the Science Payload. The other telemetry units supplied by CSBF were powered by an independent power generation and distribution system and are not included in the Science power budget.}
\end{table}

\autoref{tab:power_budget} presents the budgeted and actual power consumption of the science payload. 
After pointing was established, the power generating capacity of the photovoltaic array exceeded both the budget and the actual consumption. 
All electronics units, with the exception of the above-mentioned switch during the power cycle, consumed power within their expected range throughout the nominal flight operation period. Nominal power was also delivered to the Si(Li) detector bias, Tracker front-end readout, and TOF SiPM bias by the respective custom units.

\subsection{Data Volume and Telemetry}\label{sec:tmcm}
The full data volume written to onboard drives exceeded \quant{15.5}{TB}, 
distributed between the GCU drives and dedicated drives for the TOF and Tracker systems. 
The nominal event data packets, along with housekeeping data packets collected from the full payload, exceeded \quant{0.8}{TB}. Together, these packets were saved to the GCU drives and formed the basis of the telemetry stream. 
In addition, \squant{13.5}{TB} of raw digitized TOF waveforms from a subset of events were saved to a dedicated onboard drives, together with \squant{0.6}{TB} of reduced TOF data and TOF housekeeping data. 
Meanwhile, the full digitized Tracker dataset, including energy depositions below a software threshold imposed on the nominal event data packets, comprised \squant{0.6}{TB} on its own dedicated drive. 
Note that these figures reflect the data size without compression and do not double-count data saved to redundant onboard drives.

As detailed in \cite{GapsInst}, GAPS flew several CSBF-provided transmitters and receivers to facilitate telemetry and commands. 
In particular, the GAPS flight demonstrated the successful use of Starlink for telemetry and commands from an Antarctic balloon platform. Commands were forwarded to the payload via a tunnel over a secure shell connection. Downlink of $>$\quant{4}{Mbps} was achieved via the User Datagram Protocol. Performance was stable over the flight trajectory except during intermittent outages and system updates. The result was live telemetry for $>$$95\%$ of triggered events, in addition to calibration and monitoring data. 
Note that the \quant{4}{Mbps} figure reflects the live GAPS telemetry bandwidth, rather than a limitation of Starlink in Antarctica.


\section{Flight Data}\label{sec:data}

\begin{figure*}
\centering
\begin{overpic}[width=\textwidth,trim= 0 0 0 0, clip]{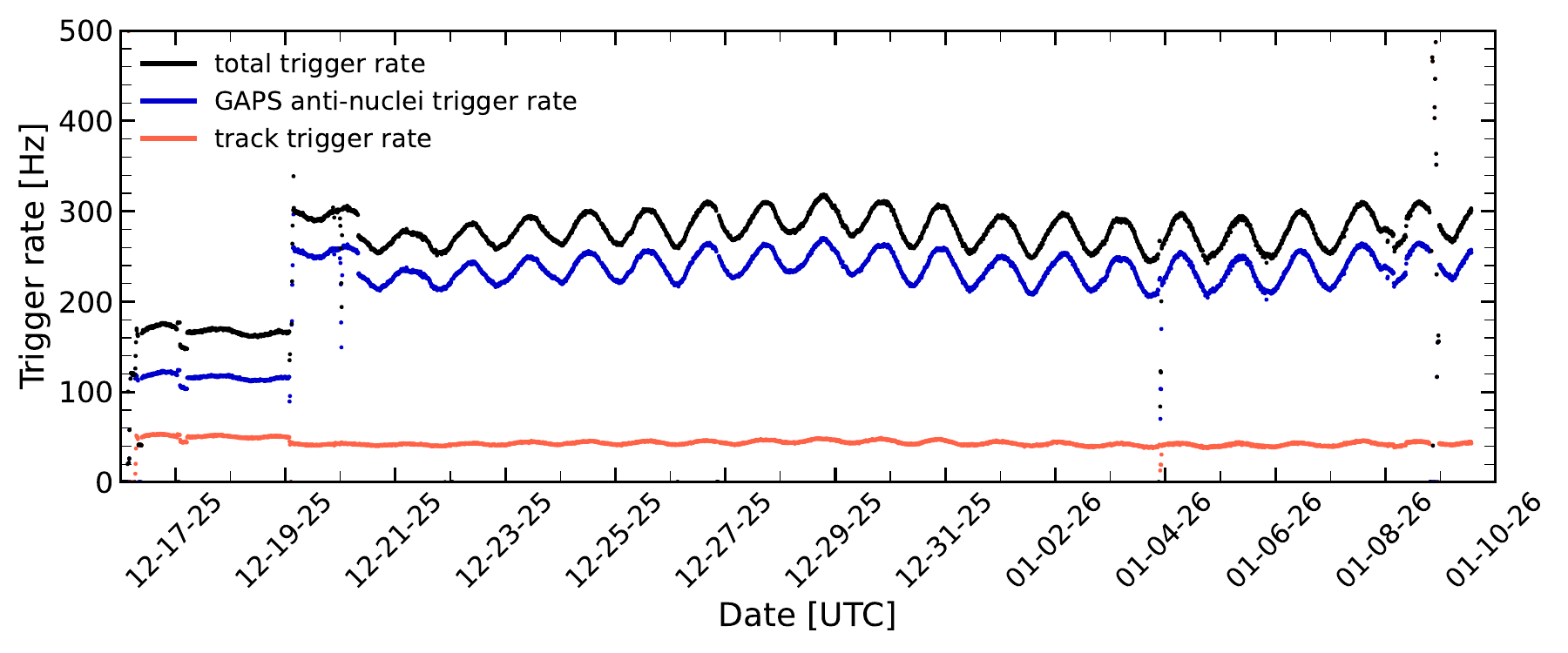}
\end{overpic}
\caption{\label{fig:trig_rate}The total trigger rate (black) is the sum of that recorded with the high-multiplicity \texttt{Antiparticle} trigger (blue) and the \texttt{Track} trigger (red). Daily fluctuations  are related to altitude. Trigger thresholds were adjusted a few days into the flight, after a gain calibration using the in-flight data. The rate occasionally drops to zero during periods of in-flight calibration.
}
\end{figure*}

\autoref{fig:trig_rate} presents the triggered event rate throughout the flight. GAPS operated using two trigger modes simultaneously. In total, more than550 million triggered events were recorded. The majority of the system triggers satisfied the high-multiplicity \texttt{Antiparticle} trigger, which used d$E$/d$x$ losses, isotropy, and multiplicity of energy depositions in the TOF to reduce the 10s of kHz of cosmic rays incident on the instrument to 100s of Hz of triggered events. Meanwhile, the less-restrictive \texttt{Track} trigger, which was satisfied by at least one energy deposition over threshold in both the inner and outer TOF, allowed readout of a highly pre-scaled sample of the full incident ionizing particle flux.

\autoref{fig:dataMC} and \autoref{fig:heavy} illustrate several distinct event types observed in the flight data, with similar morphologies to those observed in simulations of signal and background species. 
Events recorded with the \texttt{Track} trigger include single tracks that stop in the Tracker, including the example in \autoref{fig:dataMC}, as well as through-going tracks (not illustrated); such low-hit-multiplicity events are rejected by the \texttt{Antiparticle} trigger. 
As expected based on simulations, many of the \texttt{Antiparticle} triggers are forward showers, including the example displayed in \autoref{fig:dataMC}. 
Isotropic events are also observed, with a range of secondary track multiplicity illustrated by the two example events displayed in \autoref{fig:dataMC} and \autoref{fig:heavy}. 
Observation of such events verifies system performance including the trigger, event-building, and the ability to reconstruct complex multi-track topologies in data. 
As detailed in \autoref{sec:pid}, the reconstructed track topology is one of the several metrics used for particle identification.


\section{Conclusion}\label{sec:conclusion}
The first GAPS science payload flew for 25 days, 2 hours, and 53 minutes during the 2025/26 NASA Antarctic long-duration balloon season. After circumnavigating the continent twice, the flight was terminated 50 miles from the launch site near McMurdo Station, enabling in-season recovery of all detector elements and electronics units for use in future flights. 

More than 550 million triggers were recorded. Data from the first flight will lead to an antiproton spectrum extending for the first time to energies below \textasciitilde{\quant{0.2}{GeV}}, daily spectra of light positive nuclei, and unique sensitivity to low-energy antideuterons and antihelium-3. 
Flight two will probe antideuteron fluxes predicted by realistic dark matter models, and flight three will open sensitivity to a broader range of generic dark matter models with antideuterons. 
All flights provide leading sensitivity to low-energy cosmic antihelium as well as precision measurements of light nucleus spectra for heliospheric modeling and solar physics. 

\section*{Acknowledgment}

We are grateful to the intrepid team at Columbia Scientific Balloon Facility for launching GAPS into the stratosphere, for working with us to ensure smooth operations every hour we were aloft, and for supporting our team during the years and days leading up to launch as well as during recovery of the payload. 
We thank NASA's Balloon Program Office for their support, without which our science would not be possible. 
We are also indebted to the National Science Foundation's Antarctic Support Contract and particularly to the LDB team, whose logistical, moral, and caloric support made this work both possible and enjoyable.

We thank everyone who monitored the payload in shifts during the GAPS flight, ensuring smooth operation. In addition to the authors, these include 
Aira Higuchi
, Ayane Nagatsuka
, Akinori Ohba
, Emi Sato
, and Yuka Takenaka
.

This work is supported in the U.S. by NASA Astrophysics Research and Analysis GAPS grants
(NNX17AB44G, NNX17AB46G, NNX17AB47G, 80NSSC21K1877) PI, C. Hailey, in Japan by
JAXA/ISAS Small Science Program FY2017, and in Italy by Istituto Nazionale di Fisica Nucleare
(INFN) and by the Italian Space Agency through the ASI INFN agreement n.\  2018-28-HH.0:\ 
``Partecipazione italiana al GAPS - General AntiParticle Spectrometer''. H. Fuke is supported by
JSPS KAKENHI grants (JP17H01136, JP19H05198, JP22KK0042, and JP22H00147). K.\ Perez, G.\ Bridges, K.\ Pappas, and S.\ Vickers are  supported by Heising-Simons Foundation awards 2023-4617 and 2025-6055. R.A.\ Ong receives support from the UCLA Division of Physical Sciences.
Oak Ridge National  Laboratory is operated by UT-Battelle, LLC, under contract DE-AC05-00OR22725 with the U.S. Department of Energy (DOE). The Dunlap Institute is funded through an endowment established by the David Dunlap family and the University of Toronto. 
S.\ Feldman was supported through the National Science Foundation Graduate Research Fellowship under grant 2034835. The contributions of C.\ Gerrity were supported by NASA under award No.\ 80NSSC19K1425 of the Future Investigators in NASA Earth and Space Science and Technology (FINESST) program. K.\ Yee is supported through the National Science Foundation Graduate Research Fellowship under grant 2141064. K.\ Aoyama receives support from JSPS KAKENHI grant JP24K22891. M.\ Kozai receives support from JSPS KAKENHI grant JP20K14505. K.\ Mizukoshi receives support from JSPS KAKENHI grants (JP22K20375 and JP24K17079). S.\ Okazaki receives support from JSPS KAKENHI grants (JP18K13928 and JP22KK0042). Y.\ Shimizu receives support from JSPS KAKENHI grants (JP20K04002, JP22KK0042, JP23K03436). M.\ Xiao, Z.\ Wu and J.\ Yang receive support from Yangyang Development Fund. 

The technical support and advanced computing resources from University of Hawaii Information Technology Services – Cyberinfrastructure, funded in part by the National Science Foundation MRI Grant No.\ 1920304, are appreciated. This research was performed using resources provided by the Open Science Grid \cite{osg07,osg09,OSGPool,OSDF}, which is supported by the National Science Foundation Grant Nos.\ 2030508 and 2323298.

\section*{Statement of AI Usage}

During the preparation of this work, the authors used Claude (Anthropic) to write scripts to query a database, as an occasional thesaurus, and for proofreading. The authors reviewed and edited the output as needed and take full responsibility for the content of the published article.

\bibliographystyle{naturemag_noURL}
\bibliography{main}

\begin{thebibliography}{10}
\expandafter\ifx\csname url\endcsname\relax
  \def\url#1{\texttt{#1}}\fi
\expandafter\ifx\csname urlprefix\endcsname\relax\def\urlprefix{URL }\fi
\providecommand{\bibinfo}[2]{#2}
\providecommand{\eprint}[2][]{\url{#2}}

\bibitem{indirectReview2020}
\bibinfo{author}{Pérez de~los Heros, C.}
\newblock \bibinfo{title}{Status, challenges and directions in indirect dark matter searches}.
\newblock \emph{\bibinfo{journal}{Symmetry}} \textbf{\bibinfo{volume}{12}} (\bibinfo{year}{2020}).

\bibitem{Calore22}
\bibinfo{author}{{Calore}, F.} \emph{et~al.}
\newblock \bibinfo{title}{{AMS}-02 antiprotons and dark matter: Trimmed hints and robust bounds}.
\newblock \emph{\bibinfo{journal}{SciPost Physics}} \textbf{\bibinfo{volume}{12}}, \bibinfo{pages}{163} (\bibinfo{year}{2022}).
\newblock \href{https://arxiv.org/abs/2202.03076}{arXiv:2202.03076}.

\bibitem{DbarReview}
\bibinfo{author}{Doetinchem, P.~V.} \emph{et~al.}
\newblock \bibinfo{title}{Cosmic-ray antinuclei as messengers of new physics: status and outlook for the new decade}.
\newblock \emph{\bibinfo{journal}{\jcap}} \textbf{\bibinfo{volume}{2020}}, \bibinfo{pages}{035--035} (\bibinfo{year}{2020}).
\newblock \href{https://arxiv.org/abs/2002.04163}{arXiv:2002.04163}.

\bibitem{AMSPbar}
\bibinfo{author}{{Aguilar}, M.} \emph{et~al.}
\newblock \bibinfo{title}{Antiproton flux, antiproton-to-proton flux ratio, and properties of elementary particle fluxes in primary cosmic rays measured with the {Alpha Magnetic Spectrometer} on the {International Space Station}}.
\newblock \emph{\bibinfo{journal}{\prl}} \textbf{\bibinfo{volume}{117}}, \bibinfo{pages}{091103} (\bibinfo{year}{2016}).

\bibitem{Aguilar21}
\bibinfo{author}{Aguilar, M.} \emph{et~al.}
\newblock \bibinfo{title}{{The Alpha Magnetic Spectrometer (AMS)} on the {International Space Station}: Part {II} — results from the first seven years}.
\newblock \emph{\bibinfo{journal}{Physics Reports}} \textbf{\bibinfo{volume}{894}}, \bibinfo{pages}{1--116} (\bibinfo{year}{2021}).

\bibitem{Goodenough09}
\bibinfo{author}{{Goodenough}, L.} \& \bibinfo{author}{{Hooper}, D.}
\newblock \bibinfo{title}{Possible evidence for dark matter annihilation in the inner {Milky Way} from the {Fermi Gamma Ray Space Telescope}}.
\newblock \emph{\bibinfo{journal}{arXiv e-prints}} \bibinfo{pages}{arXiv:0910.2998} (\bibinfo{year}{2009}).
\newblock \href{https://arxiv.org/abs/0910.2998}{arXiv:0910.2998}.

\bibitem{PamelaPositrons}
\bibinfo{author}{Adriani, O.} \emph{et~al.}
\newblock \bibinfo{title}{Cosmic-ray positron energy spectrum measured by {PAMELA}}.
\newblock \emph{\bibinfo{journal}{Phys. Rev. Lett.}} \textbf{\bibinfo{volume}{111}}, \bibinfo{pages}{081102} (\bibinfo{year}{2013}).

\bibitem{LATpositrons}
\bibinfo{author}{Ackermann, M.} \emph{et~al.}
\newblock \bibinfo{title}{Measurement of separate cosmic-ray electron and positron spectra with the {Fermi Large Area Telescope}}.
\newblock \emph{\bibinfo{journal}{Phys. Rev. Lett.}} \textbf{\bibinfo{volume}{108}}, \bibinfo{pages}{011103} (\bibinfo{year}{2012}).

\bibitem{CaletPositrons}
\bibinfo{author}{{Adriani}, O.} \emph{et~al.}
\newblock \bibinfo{title}{Energy spectrum of cosmic-ray electron and positron from 10 gev to 3 tev observed with the {Calorimetric Electron Telescope} on the {International Space Station}}.
\newblock \emph{\bibinfo{journal}{\prl}} \textbf{\bibinfo{volume}{119}}, \bibinfo{pages}{181101} (\bibinfo{year}{2017}).
\newblock \href{https://arxiv.org/abs/1712.01711}{arXiv:1712.01711}.

\bibitem{DampePositrons}
\bibinfo{author}{{DAMPE Collaboration}} \emph{et~al.}
\newblock \bibinfo{title}{{Direct detection of a break in the teraelectronvolt cosmic-ray spectrum of electrons and positrons}}.
\newblock \emph{\bibinfo{journal}{\nat}} \textbf{\bibinfo{volume}{552}}, \bibinfo{pages}{63--66} (\bibinfo{year}{2017}).
\newblock \href{https://arxiv.org/abs/1711.10981}{arXiv:1711.10981}.

\bibitem{Aguilar19}
\bibinfo{author}{Aguilar, M.} \emph{et~al.}
\newblock \bibinfo{title}{Towards understanding the origin of cosmic-ray positrons}.
\newblock \emph{\bibinfo{journal}{Phys. Rev. Lett.}} \textbf{\bibinfo{volume}{122}}, \bibinfo{pages}{041102} (\bibinfo{year}{2019}).

\bibitem{Brauninger09}
\bibinfo{author}{Br\"{a}uninger, C.~B.} \& \bibinfo{author}{Cirelli, M.}
\newblock \bibinfo{title}{Anti-deuterons from heavy dark matter}.
\newblock \emph{\bibinfo{journal}{Physics Letters B}} \textbf{\bibinfo{volume}{678}}, \bibinfo{pages}{20--31} (\bibinfo{year}{2009}).
\newblock \href{https://arxiv.org/abs/0904.1165}{arXiv:0904.1165}.

\bibitem{Berlin14}
\bibinfo{author}{Berlin, A.}, \bibinfo{author}{Hooper, D.} \& \bibinfo{author}{McDermott, S.~D.}
\newblock \bibinfo{title}{Simplified dark matter models for the galactic center gamma-ray excess}.
\newblock \emph{\bibinfo{journal}{\prd}} \textbf{\bibinfo{volume}{89}}, \bibinfo{pages}{115022} (\bibinfo{year}{2014}).
\newblock \href{https://arxiv.org/abs/1404.0022}{arXiv:1404.0022}.

\bibitem{Serksnyte22}
\bibinfo{author}{{\ifmmode \check{S}\else \v{S}\fi{}}erk{\ifmmode \check{s}\else \v{s}\fi{}}nyt{\ifmmode \dot{e}\else \.{e}\fi{}}, L.} \emph{et~al.}
\newblock \bibinfo{title}{Reevaluation of the cosmic antideuteron flux from cosmic-ray interactions and from exotic sources}.
\newblock \emph{\bibinfo{journal}{\prd}} \textbf{\bibinfo{volume}{105}}, \bibinfo{pages}{083021} (\bibinfo{year}{2022}).

\bibitem{Korwar25}
\bibinfo{author}{Korwar, M.} \& \bibinfo{author}{Profumo, S.}
\newblock \bibinfo{title}{Late-forming black holes and the antiproton, gamma-ray, and antihelium excesses}.
\newblock \emph{\bibinfo{journal}{\prd}} \textbf{\bibinfo{volume}{111}}, \bibinfo{pages}{023032} (\bibinfo{year}{2025}).

\bibitem{Randall20}
\bibinfo{author}{Randall, L.} \& \bibinfo{author}{Xu, W.~L.}
\newblock \bibinfo{title}{Searching for dark photon dark matter with cosmic ray antideuterons}.
\newblock \emph{\bibinfo{journal}{\jhep}} \textbf{\bibinfo{volume}{2020}} (\bibinfo{year}{2020}).

\bibitem{DiMauro26}
\bibinfo{author}{Mauro, M.~D.} \emph{et~al.}
\newblock \bibinfo{title}{Enhanced cosmic-ray antinuclei fluxes with dark matter annihilation into {SUEPs}} (\bibinfo{year}{2026}).
\newblock \href{https://arxiv.org/abs/2602.15132}{arXiv:2602.15132}.

\bibitem{BessDbar24}
\bibinfo{author}{Sakai, K.} \emph{et~al.}
\newblock \bibinfo{title}{Search for antideuterons of cosmic origin using the {BESS-Polar II} magnetic-rigidity spectrometer}.
\newblock \emph{\bibinfo{journal}{Phys. Rev. Lett.}} \textbf{\bibinfo{volume}{132}}, \bibinfo{pages}{131001} (\bibinfo{year}{2024}).

\bibitem{BessHebar12}
\bibinfo{author}{Abe, K.} \emph{et~al.}
\newblock \bibinfo{title}{Search for antihelium with the {BESS-Polar Spectrometer}}.
\newblock \emph{\bibinfo{journal}{Phys. Rev. Lett.}} \textbf{\bibinfo{volume}{108}}, \bibinfo{pages}{131301} (\bibinfo{year}{2012}).

\bibitem{2022cosp...44.2082c}
\bibinfo{author}{{Chang}, Y.-H.}
\newblock \bibinfo{title}{{Cosmic Anti-Deuterons}}.
\newblock In \emph{\bibinfo{booktitle}{44th COSPAR Scientific Assembly. Held 16-24 July}}, vol.~\bibinfo{volume}{44}, \bibinfo{pages}{2082} (\bibinfo{year}{2022}).

\bibitem{2022cosp...44.2083c}
\bibinfo{author}{{Choutko}, V.}
\newblock \bibinfo{title}{{Cosmic Heavy Anti-Matter}}.
\newblock In \emph{\bibinfo{booktitle}{44th COSPAR Scientific Assembly. Held 16-24 July}}, vol.~\bibinfo{volume}{44}, \bibinfo{pages}{2083} (\bibinfo{year}{2022}).

\bibitem{Acharya18}
\bibinfo{author}{{Acharya}, S.} \emph{et~al.}
\newblock \bibinfo{title}{{Production of deuterons, tritons, $^{3}$He nuclei, and their antinuclei in p p collisions at {\ensuremath{\sqrt{}}}\{s \}=0.9 , 2.76, and 7 TeV}}.
\newblock \emph{\bibinfo{journal}{\prc}} \textbf{\bibinfo{volume}{97}}, \bibinfo{pages}{024615} (\bibinfo{year}{2018}).
\newblock \href{https://arxiv.org/abs/1709.08522}{arXiv:1709.08522}.

\bibitem{Shukla_2020}
\bibinfo{author}{Shukla, A.}, \bibinfo{author}{Datta, A.}, \bibinfo{author}{von Doetinchem, P.}, \bibinfo{author}{Gomez-Coral, D.-M.} \& \bibinfo{author}{Kanitz, C.}
\newblock \bibinfo{title}{Large-scale simulations of antihelium production in cosmic-ray interactions}.
\newblock \emph{\bibinfo{journal}{\prd}} \textbf{\bibinfo{volume}{102}} (\bibinfo{year}{2020}).

\bibitem{bykov2023antistarspossiblesourcesantihelium}
\bibinfo{author}{Bykov, A.}, \bibinfo{author}{Postnov, K.}, \bibinfo{author}{Bondar, A.}, \bibinfo{author}{Blinnikov, S.} \& \bibinfo{author}{Dolgov, A.}
\newblock \bibinfo{title}{{Antistars as possible sources of antihelium cosmic rays}}.
\newblock \emph{\bibinfo{journal}{JCAP}} \textbf{\bibinfo{volume}{08}}, \bibinfo{pages}{027} (\bibinfo{year}{2023}).
\newblock \href{https://arxiv.org/abs/2304.04623}{arXiv:2304.04623}.

\bibitem{Fedderke2024Fireball}
\bibinfo{author}{Fedderke, M.~A.}, \bibinfo{author}{Kaplan, D.~E.}, \bibinfo{author}{Mathur, A.}, \bibinfo{author}{Rajendran, S.} \& \bibinfo{author}{Tanin, E.~H.}
\newblock \bibinfo{title}{Fireball antinucleosynthesis}.
\newblock \emph{\bibinfo{journal}{\prd}} \textbf{\bibinfo{volume}{109}}, \bibinfo{pages}{123028} (\bibinfo{year}{2024}).
\newblock \href{https://arxiv.org/abs/2402.15581}{arXiv:2402.15581}.

\bibitem{Winkler2023StronglyCoupledAntihelium}
\bibinfo{author}{Winkler, M.~W.}, \bibinfo{author}{{De La Torre Luque}, P.} \& \bibinfo{author}{Linden, T.}
\newblock \bibinfo{title}{Cosmic ray antihelium from a strongly coupled dark sector}.
\newblock \emph{\bibinfo{journal}{\prd}} \textbf{\bibinfo{volume}{107}}, \bibinfo{pages}{123035} (\bibinfo{year}{2023}).
\newblock \href{https://arxiv.org/abs/2211.00025}{arXiv:2211.00025}.

\bibitem{dimauro2026enhancedcosmicrayantinucleifluxes}
\bibinfo{author}{Mauro, M.~D.} \emph{et~al.}
\newblock \bibinfo{title}{Enhanced cosmic-ray antinuclei fluxes with dark matter annihilation into sueps} (\bibinfo{year}{2026}).
\newblock \urlprefix\url{https://arxiv.org/abs/2602.15132}.
\newblock \href{https://arxiv.org/abs/2602.15132}{arXiv:2602.15132}.

\bibitem{Mori}
\bibinfo{author}{{Mori}, K.} \emph{et~al.}
\newblock \bibinfo{title}{{A novel antimatter detector based on X-ray deexcitation of exotic atoms}}.
\newblock \emph{\bibinfo{journal}{\apj}} \textbf{\bibinfo{volume}{566}}, \bibinfo{pages}{604--616} (\bibinfo{year}{2002}).
\newblock \href{https://arxiv.org/abs/astro-ph/0109463}{arXiv:astro-ph/0109463}.

\bibitem{HaileyGAPS1}
\bibinfo{author}{{Hailey}, C.~J.}
\newblock \bibinfo{title}{An indirect search for dark matter using antideuterons: the {GAPS Experiment}}.
\newblock \emph{\bibinfo{journal}{New Journal of Physics}} \textbf{\bibinfo{volume}{11}}, \bibinfo{pages}{105022} (\bibinfo{year}{2009}).

\bibitem{HaileyGAPS2}
\bibinfo{author}{{Hailey}, C.~J.} \emph{et~al.}
\newblock \bibinfo{title}{{Antideuteron based dark matter search with GAPS: Current progress and future prospects}}.
\newblock \emph{\bibinfo{journal}{\asr}} \textbf{\bibinfo{volume}{51}}, \bibinfo{pages}{290--296} (\bibinfo{year}{2013}).

\bibitem{AntideuteronAramakiSensitivity}
\bibinfo{author}{{Aramaki}, T.} \emph{et~al.}
\newblock \bibinfo{title}{Antideuteron sensitivity for the {GAPS Experiment}}.
\newblock \emph{\bibinfo{journal}{\astropart}} \textbf{\bibinfo{volume}{74}}, \bibinfo{pages}{6--13} (\bibinfo{year}{2016}).
\newblock \href{https://arxiv.org/abs/1506.02513}{arXiv:1506.02513}.

\bibitem{AntiprotonAramakiSensitivity}
\bibinfo{author}{{Aramaki}, T.} \emph{et~al.}
\newblock \bibinfo{title}{Potential for precision measurement of low-energy antiprotons with {GAPS} for dark matter and primordial black hole physics}.
\newblock \emph{\bibinfo{journal}{\astropart}} \textbf{\bibinfo{volume}{59}}, \bibinfo{pages}{12--17} (\bibinfo{year}{2014}).
\newblock \href{https://arxiv.org/abs/1401.8245}{arXiv:1401.8245}.

\bibitem{GapsAntiprotonSensitivity}
\bibinfo{author}{{Rogers}, F.} \emph{et~al.}
\newblock \bibinfo{title}{{Sensitivity of the {GAPS} experiment to low-energy cosmic-ray antiprotons}}.
\newblock \emph{\bibinfo{journal}{\astropart}} \textbf{\bibinfo{volume}{145}}, \bibinfo{pages}{102791} (\bibinfo{year}{2023}).
\newblock \href{https://arxiv.org/abs/2206.12991}{arXiv:2206.12991}.

\bibitem{GapsHeBarSensitivity}
\bibinfo{author}{{Saffold}, N.} \emph{et~al.}
\newblock \bibinfo{title}{Cosmic antihelium-3 nuclei sensitivity of the {GAPS Experiment}}.
\newblock \emph{\bibinfo{journal}{\astropart}} \textbf{\bibinfo{volume}{130}}, \bibinfo{pages}{102580} (\bibinfo{year}{2021}).
\newblock \href{https://arxiv.org/abs/2012.05834}{arXiv:2012.05834}.

\bibitem{StoesslICRC21}
\bibinfo{author}{Stoessl, A.}
\newblock \bibinfo{title}{Searching for cosmic antihelium nuclei with the {GAPS Experiment}}.
\newblock In \emph{\bibinfo{booktitle}{Proceedings of 37th International Cosmic Ray Conference {\textemdash} PoS(ICRC2021)}}, vol. \bibinfo{volume}{395}, \bibinfo{pages}{499} (\bibinfo{year}{2021}).

\bibitem{MuniniDeuteron}
\bibinfo{author}{Munini, R.} \& \bibinfo{author}{Lenni, A.}
\newblock \bibinfo{title}{{The identification of the cosmic-ray light nuclei with the {GAPS Experiment}}}.
\newblock In \emph{\bibinfo{booktitle}{Proceedings of 38th International Cosmic Ray Conference {\textemdash} PoS(ICRC2023)}}, vol. \bibinfo{volume}{444}, \bibinfo{pages}{179} (\bibinfo{year}{2023}).

\bibitem{Miles25}
\bibinfo{author}{Miles, D.~M.}
\newblock \bibinfo{title}{Great observatories maturation: a review of {NASA} astrophysics development through suborbital rocket and balloon programs} (\bibinfo{year}{2025}).
\newblock \href{https://arxiv.org/abs/2507.07289}{arXiv:2507.07289}.

\bibitem{KEK06}
\bibinfo{author}{{Hailey}, C.~J.} \emph{et~al.}
\newblock \bibinfo{title}{{Accelerator testing of the general antiparticle spectrometer; a novel approach to indirect dark matter detection}}.
\newblock \emph{\bibinfo{journal}{\jcap}} \textbf{\bibinfo{volume}{2006}}, \bibinfo{pages}{007} (\bibinfo{year}{2006}).
\newblock \href{https://arxiv.org/abs/astro-ph/0509587}{arXiv:astro-ph/0509587}.

\bibitem{KEK13}
\bibinfo{author}{{Aramaki}, T.} \emph{et~al.}
\newblock \bibinfo{title}{{A measurement of atomic X-ray yields in exotic atoms and implications for an antideuteron-based dark matter search}}.
\newblock \emph{\bibinfo{journal}{\astropart}} \textbf{\bibinfo{volume}{49}}, \bibinfo{pages}{52--62} (\bibinfo{year}{2013}).
\newblock \href{https://arxiv.org/abs/1303.3871}{arXiv:1303.3871}.

\bibitem{geant4}
\bibinfo{author}{Agostinelli, S.} \emph{et~al.}
\newblock \bibinfo{title}{Geant4—a simulation toolkit}.
\newblock \emph{\bibinfo{journal}{\nima}} \textbf{\bibinfo{volume}{506}}, \bibinfo{pages}{250--303} (\bibinfo{year}{2003}).

\bibitem{Reconstruction}
\bibinfo{author}{Munini, R.} \emph{et~al.}
\newblock \bibinfo{title}{The antinucleus annihilation reconstruction algorithm of the {GAPS Experiment}}.
\newblock \emph{\bibinfo{journal}{\astropart}} \textbf{\bibinfo{volume}{133}}, \bibinfo{pages}{102640} (\bibinfo{year}{2021}).
\newblock \href{https://arxiv.org/abs/2109.00753}{arXiv:2109.00753}.

\bibitem{GapsInst}
\bibinfo{author}{{GAPS Collaboration}} \emph{et~al.}
\newblock \bibinfo{title}{The {General Antiparticle Spectrometer (GAPS)} {Antarctic} balloon payload}.
\newblock \emph{\bibinfo{journal}{\nima}} \textbf{\bibinfo{volume}{1095}}, \bibinfo{pages}{172167} (\bibinfo{year}{2027}).
\newblock \href{https://arxiv.org/abs/2604.19830}{arXiv:2604.19830}.

\bibitem{Semikon}
\bibinfo{author}{{Aramaki}, T.} \emph{et~al.}
\newblock \bibinfo{title}{Development of large format {Si(Li)} detectors for the {GAPS} dark matter experiment}.
\newblock \emph{\bibinfo{journal}{\nima}} \textbf{\bibinfo{volume}{682}}, \bibinfo{pages}{90--96} (\bibinfo{year}{2012}).

\bibitem{PerezSiLi}
\bibinfo{author}{{Perez}, K.} \emph{et~al.}
\newblock \bibinfo{title}{Fabrication of low-cost, large-area prototype {Si(Li)} detectors for the {GAPS} experiment}.
\newblock \emph{\bibinfo{journal}{\nima}} \textbf{\bibinfo{volume}{905}}, \bibinfo{pages}{12--21} (\bibinfo{year}{2018}).
\newblock \href{https://arxiv.org/abs/1807.07912}{arXiv:1807.07912}.

\bibitem{KozaiSiLi}
\bibinfo{author}{{Kozai}, M.} \emph{et~al.}
\newblock \bibinfo{title}{Developing a mass-production model of large-area {Si(Li)} detectors with high operating temperatures}.
\newblock \emph{\bibinfo{journal}{\nima}} \textbf{\bibinfo{volume}{947}}, \bibinfo{pages}{162695} (\bibinfo{year}{2019}).
\newblock \href{https://arxiv.org/abs/1906.05577}{arXiv:1906.05577}.

\bibitem{KozaiIEEE}
\bibinfo{author}{{Kozai}, M.} \emph{et~al.}
\newblock \bibinfo{title}{Development of large-area lithium-drifted silicon detectors for the {GAPS Experiment}}.
\newblock \emph{\bibinfo{journal}{2018 IEEE Nuclear Science Symposium and Medical Imaging Conference (2018 NSS/MIC)}}  (\bibinfo{year}{2018}).
\newblock \href{https://arxiv.org/abs/1812.07255}{arXiv:1812.07255}.

\bibitem{RogersSiLi}
\bibinfo{author}{{Rogers}, F.} \emph{et~al.}
\newblock \bibinfo{title}{Large-area {Si(Li)} detectors for {X-ray} spectrometry and particle tracking in the {GAPS Experiment}}.
\newblock \emph{\bibinfo{journal}{\jinst}} \textbf{\bibinfo{volume}{14}}, \bibinfo{pages}{P10009} (\bibinfo{year}{2019}).
\newblock \href{https://arxiv.org/abs/1906.00054}{arXiv:1906.00054}.

\bibitem{RogersIEEE}
\bibinfo{author}{Rogers, F.} \emph{et~al.}
\newblock \bibinfo{title}{Large-area {Si(Li)} detectors for {X-ray} spectrometry and particle tracking for the {GAPS} experiment}.
\newblock In \emph{\bibinfo{booktitle}{2019 IEEE Nuclear Science Symposium and Medical Imaging Conference (NSS/MIC)}}, \bibinfo{pages}{1--3} (\bibinfo{year}{2019}).
\newblock \href{https://arxiv.org/abs/1912.06571}{arXiv:1912.06571}.

\bibitem{Kozai21}
\bibinfo{author}{Kozai, M.} \emph{et~al.}
\newblock \bibinfo{title}{Statistical investigation of the large-area {Si(Li)} detectors mass-produced for the {GAPS} experiment}.
\newblock \emph{\bibinfo{journal}{\nima}} \textbf{\bibinfo{volume}{1034}}, \bibinfo{pages}{166820} (\bibinfo{year}{2022}).
\newblock \href{https://arxiv.org/abs/2111.06100}{arXiv:2111.06100}.

\bibitem{Xiao23}
\bibinfo{author}{{Xiao}, M.} \emph{et~al.}
\newblock \bibinfo{title}{Large-scale detector testing for the {GAPS Si(Li)} tracker}.
\newblock \emph{\bibinfo{journal}{\tns}} \textbf{\bibinfo{volume}{70}}, \bibinfo{pages}{2125--2133} (\bibinfo{year}{2023}).
\newblock \href{https://arxiv.org/abs/2305.00283}{arXiv:2305.00283}.

\bibitem{Manghisoni15}
\bibinfo{author}{Manghisoni, M.}, \bibinfo{author}{Comotti, D.}, \bibinfo{author}{Gaioni, L.}, \bibinfo{author}{Ratti, L.} \& \bibinfo{author}{Re, V.}
\newblock \bibinfo{title}{Dynamic compression of the signal in a charge sensitive amplifier: From concept to design}.
\newblock \emph{\bibinfo{journal}{\tns}} \textbf{\bibinfo{volume}{62}}, \bibinfo{pages}{2318--2326} (\bibinfo{year}{2015}).

\bibitem{Manghisoni18}
\bibinfo{author}{Manghisoni, M.}, \bibinfo{author}{Comotti, D.}, \bibinfo{author}{Gaioni, L.}, \bibinfo{author}{Ratti, L.} \& \bibinfo{author}{Re, V.}
\newblock \bibinfo{title}{Dynamic compression of the signal in a charge sensitive amplifier: Experimental results}.
\newblock \emph{\bibinfo{journal}{\tns}} \textbf{\bibinfo{volume}{65}}, \bibinfo{pages}{636--644} (\bibinfo{year}{2018}).

\bibitem{Manghisoni21}
\bibinfo{author}{Manghisoni, M.} \emph{et~al.}
\newblock \bibinfo{title}{Low-noise analog channel for the readout of the {Si(Li)} detector of the {GAPS} {Experiment}}.
\newblock \emph{\bibinfo{journal}{\tns}} \textbf{\bibinfo{volume}{68}}, \bibinfo{pages}{2661--2669} (\bibinfo{year}{2021}).

\bibitem{Manghisoni23}
\bibinfo{author}{Manghisoni, M.} \emph{et~al.}
\newblock \bibinfo{title}{A 32-channels readout {ASIC} for {X-ray} spectrometry and tracking in the {GAPS experiment}}.
\newblock \emph{\bibinfo{journal}{\tns}} \textbf{\bibinfo{volume}{71}}, \bibinfo{pages}{96--105} (\bibinfo{year}{2024}).

\bibitem{OHP}
\bibinfo{author}{{Fuke}, H.} \emph{et~al.}
\newblock \bibinfo{title}{Development of a cooling system for {GAPS} using oscillating heat pipe}.
\newblock \emph{\bibinfo{journal}{Transactions JSASS Aerospace Technology, Japan}} \textbf{\bibinfo{volume}{14}}, \bibinfo{pages}{17--26} (\bibinfo{year}{2016}).

\bibitem{CapillaryHeatPipe}
\bibinfo{author}{{Okazaki}, S.}, \bibinfo{author}{{Fuke}, H.}, \bibinfo{author}{{Miyazaki}, Y.} \& \bibinfo{author}{{Takahashi}, N.}
\newblock \bibinfo{title}{{Meter-scale multi-loop capillary heat pipe}}.
\newblock \emph{\bibinfo{journal}{Applied Thermal Engineering}} \textbf{\bibinfo{volume}{141}}, \bibinfo{pages}{20--28} (\bibinfo{year}{2018}).

\bibitem{FukeOHPIEEE}
\bibinfo{author}{Fuke, H.}, \bibinfo{author}{Okazaki, S.}, \bibinfo{author}{Kondo, M.}, \bibinfo{author}{Kawachi, A.} \& \bibinfo{author}{Ogawa, H.}
\newblock \bibinfo{title}{Low-power, large-scale distributed hybrid thermal system to cool silicon detectors in the {GAPS} instrument}.
\newblock In \emph{\bibinfo{booktitle}{2019 IEEE Nuclear Science Symposium and Medical Imaging Conference (NSS/MIC)}}, \bibinfo{pages}{1--3} (\bibinfo{year}{2019}).

\bibitem{Fuke24}
\bibinfo{author}{Fuke, H.} \emph{et~al.}
\newblock \bibinfo{title}{Operation concept of the {GAPS} thermal control system}.
\newblock \emph{\bibinfo{journal}{Journal of Evolving Space Activities}} \textbf{\bibinfo{volume}{2}}, \bibinfo{pages}{156} (\bibinfo{year}{2024}).

\bibitem{QuinnICRC19}
\bibinfo{author}{{Quinn}, S.}
\newblock \bibinfo{title}{Recent progress on the {GAPS} time of flight system}.
\newblock In \emph{\bibinfo{booktitle}{36th International Cosmic Ray Conference (ICRC2019)}}, vol.~\bibinfo{volume}{36} of \emph{\bibinfo{series}{International Cosmic Ray Conference}}, \bibinfo{pages}{128} (\bibinfo{year}{2019}).
\newblock \href{https://arxiv.org/abs/1912.01675}{arXiv:1912.01675}.

\bibitem{QuinnICRC21}
\bibinfo{author}{Quinn, S.}
\newblock \bibinfo{title}{The {GAPS} instrument: A large area time of flight and high resolution exotic atom spectrometer for cosmic antinuclei}.
\newblock In \emph{\bibinfo{booktitle}{Proceedings of 37th International Cosmic Ray Conference {\textemdash} PoS(ICRC2021)}}, vol. \bibinfo{volume}{395}, \bibinfo{pages}{079} (\bibinfo{year}{2021}).

\bibitem{Feldman23}
\bibinfo{author}{Feldman, S.~N.} \emph{et~al.}
\newblock \bibinfo{title}{The {GAPS} time-of-flight detector}.
\newblock In \emph{\bibinfo{booktitle}{Proceedings of 38th International Cosmic Ray Conference {\textemdash} PoS(ICRC2023)}}, vol. \bibinfo{volume}{444}, \bibinfo{pages}{120} (\bibinfo{year}{2023}).

\bibitem{FukePGAPS}
\bibinfo{author}{{Fuke}, H.} \emph{et~al.}
\newblock \bibinfo{title}{{The pGAPS experiment: An engineering balloon flight of prototype GAPS}}.
\newblock \emph{\bibinfo{journal}{\asr}} \textbf{\bibinfo{volume}{53}}, \bibinfo{pages}{1432--1437} (\bibinfo{year}{2014}).
\newblock \href{https://arxiv.org/abs/1303.0380}{arXiv:1303.0380}.

\bibitem{MognetPGAPS}
\bibinfo{author}{{Mognet}, S.~A.~I.} \emph{et~al.}
\newblock \bibinfo{title}{The prototype {GAPS (pGAPS)} experiment}.
\newblock \emph{\bibinfo{journal}{\nima}} \textbf{\bibinfo{volume}{735}}, \bibinfo{pages}{24--38} (\bibinfo{year}{2014}).
\newblock \href{https://arxiv.org/abs/1303.1615}{arXiv:1303.1615}.

\bibitem{DoetinchemPGAPS}
\bibinfo{author}{{von Doetinchem}, P.} \emph{et~al.}
\newblock \bibinfo{title}{The flight of the {GAPS} prototype experiment}.
\newblock \emph{\bibinfo{journal}{\astropart}} \textbf{\bibinfo{volume}{54}}, \bibinfo{pages}{93--109} (\bibinfo{year}{2014}).
\newblock \href{https://arxiv.org/abs/1307.3538}{arXiv:1307.3538}.

\bibitem{Okazaki24}
\bibinfo{author}{Okazaki, S.} \emph{et~al.}
\newblock \bibinfo{title}{Balloon flight test of a low-temperature radiator}.
\newblock \emph{\bibinfo{journal}{Journal of Evolving Space Activities}} \textbf{\bibinfo{volume}{2}}, \bibinfo{pages}{177} (\bibinfo{year}{2024}).

\bibitem{Aoyama27}
\bibinfo{author}{{Aoyama}, K.} \emph{et~al.}
\newblock \bibinfo{title}{Assessment of {ERA5}-based thermal modeling using {GAPS Antarctic} flight data}.
\newblock \emph{\bibinfo{journal}{in prep}} .

\bibitem{osg07}
\bibinfo{author}{Pordes, R.} \emph{et~al.}
\newblock \bibinfo{title}{The open science grid}.
\newblock In \emph{\bibinfo{booktitle}{J. Phys. Conf. Ser.}}, vol.~\bibinfo{volume}{78} of \emph{\bibinfo{series}{78}}, \bibinfo{pages}{012057} (\bibinfo{year}{2007}).

\bibitem{osg09}
\bibinfo{author}{Sfiligoi, I.} \emph{et~al.}
\newblock \bibinfo{title}{The pilot way to grid resources using glideinwms}.
\newblock In \emph{\bibinfo{booktitle}{2009 WRI World Congress on Computer Science and Information Engineering}}, vol.~\bibinfo{volume}{2} of \emph{\bibinfo{series}{2}}, \bibinfo{pages}{428--432} (\bibinfo{year}{2009}).

\bibitem{OSGPool}
\bibinfo{author}{OSG.}
\newblock \bibinfo{title}{Ospool}.
\newblock \bibinfo{howpublished}{https://doi.org/10.21231/906P-4D78} (\bibinfo{year}{2006}).

\bibitem{OSDF}
\bibinfo{author}{OSG.}
\newblock \bibinfo{title}{Open science data federation. osg.}
\newblock \bibinfo{howpublished}{https://doi.org/10.21231/0KVZ-VE57} (\bibinfo{year}{2015}).

\end{thebibliography}

\end{document}